\documentclass[aps,prl,reprint,superscriptaddress,longbibliography]{revtex4-2}
\usepackage[T1]{fontenc}
\usepackage[utf8]{inputenc}
\usepackage{amsmath,amssymb,graphicx,xcolor}
\graphicspath{{figures/}}
\usepackage[colorlinks=true,citecolor=blue,linkcolor=blue,urlcolor=blue]{hyperref}
\hypersetup{pdftitle={Tunable Electron-Hole Asymmetry in a Bilayer Moiré Wigner Crystal},pdfauthor={Hongsik Shin, Inkyou Lee, Youngkuk Kim}}
\begin{document}
\title{Tunable Electron-Hole Asymmetry in a Bilayer Moiré Wigner Crystal}
\author{Hongsik Shin}
\altaffiliation{These authors contributed equally to this work.}
\affiliation{Department of Physics, Sungkyunkwan University, Suwon 16419, Korea}
\author{Inkyou Lee}
\altaffiliation{These authors contributed equally to this work.}
\affiliation{Department of Physics, Sungkyunkwan University, Suwon 16419, Korea}
\author{Youngkuk Kim}
\email{youngkuk@skku.edu}
\affiliation{Department of Physics, Sungkyunkwan University, Suwon 16419, Korea}
\date{December 9, 2026}
\begin{abstract}
Experiments reveal a strong electron-hole asymmetry in doped single-layer moiré Wigner crystals, yet their bilayer counterpart remains unexplored.
We show that a bilayer moiré Wigner crystal also carries this asymmetry at total filling 2/3, but interlayer tunneling switches its origin between two mechanisms.
Using neural-network variational Monte Carlo, we first establish that the bilayer hosts layer-polarized and layer-coherent Wigner crystals and a Fermi liquid, set by interlayer tunneling and Coulomb repulsion.
At weak tunneling, the layer-polarized crystal dresses a hole more heavily than an added electron, reversing the single-layer asymmetry.
Only the hole trails a string of misplaced electrons, and its paths form a Bethe lattice on which the string model is exactly solvable.
At stronger tunneling, the layers become coherent and the single-layer asymmetry returns, with the added electron losing its quasiparticle weight and erasing charge order.
Finally, local charge fluctuations around a pinned hole, quantified by the spatially resolved quantum weight in each layer, reveal the string and point to a scanning-probe signature of layer order.
\end{abstract}
\maketitle

Moiré materials have brought Wigner crystals within reach of direct imaging and controlled doping~\cite{MakShan2022,Regan2020,Li2021,Li2024,G_Berger2026}.
Two semiconductor monolayers stacked with a twist or a lattice mismatch form a moiré layer and simulate Hubbard physics at a tunable filling~\cite{Wu2018,Tang2020}.
Strongly correlated carriers in moiré layers form Mott insulators~\cite{Tang2020,Regan2020,Wang2020}, superconductors~\cite{Xia2025,Guo2025} and fractional Chern insulators~\cite{Cai2023,Park2023,ZengFCI2023,XuFCI2023}.
Generalized Wigner crystals appear at fractional fillings of single moiré layers~\cite{Regan2020,Xu2020,Huang2021,E_Biborski2025}, and scanning probes image their charge order and charge excitations~\cite{Li2021,Li2024}.
Scanning tunneling microscopy now reveals a strong electron-hole asymmetry, with doped holes leaving the charge order partly intact and added electrons melting it into a uniform liquid~\cite{G_Berger2026}.
A mean-field picture of the folded bands accounts for the asymmetry~\cite{G_Berger2026}, whereas correlated calculations describe doping through charge-ordered states and point defects of the crystal~\cite{F16_2023,F_Candido2001,F_Kim2024}.

\begin{figure}[t]
\centering\includegraphics[width=\columnwidth]{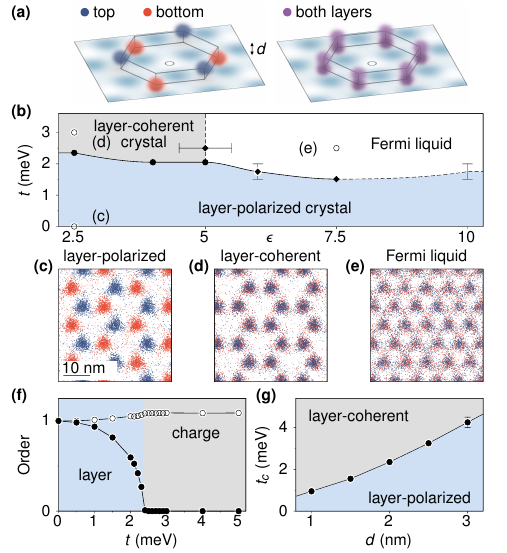}
\caption{Phases of 18 electrons in 27 moiré cells.
(a) Schematic layer-polarized and layer-coherent crystals.
(b) Phase diagram.
Circles and diamonds with bars bracket the loss of layer order and of charge order, and lines guide the eye.
(c)--(e) Sampled electron positions at the points marked in (b), 840 of 4,096 walkers, colors as in (a).
(f) Charge order (open) and layer order (filled) against $t$ at $\epsilon=2.5$, relative to $t=0$.
(g) Tunneling $t_c$ at the loss of layer order against $d$ at $\epsilon=2.5$, bracketed as in (b).}
\label{fig:1}
\end{figure}

Two coupled moiré layers add a layer order to the charge order, under the control of interlayer coupling and interlayer tunneling.
Coupled semiconductor layers host bilayer Wigner crystals~\cite{Zhou2021}, and Coulomb-coupled moiré lattices are incompressible at fractional total fillings, 2/3 included~\cite{Zeng2023}.
Mean-field theory establishes a competition between Ising and coherent layer-pseudospin orders~\cite{ZengWeiMacDonald2022}, while experiment shows that electrically controlled layer hybridization reorganizes fractional Wigner crystals~\cite{B_Ouyang2026}.
Optical measurements, however, probe the incompressibility of the total charge and leave the arrangement of the layers hidden~\cite{Zeng2023}.
A doped charge is the natural probe of such a hidden order, since its motion records the background.
A Coulomb-coupled moiré bilayer shows asymmetric stability under electron and hole doping at finite density, and semiclassical calculations distinguish vacancies from interstitials in weakly imbalanced bilayer Wigner crystals~\cite{BenMhenni2024Mixture,C_Zhuang2025}.

The dressing of a doped charge depends on the order of its background.
A hole moving through an Ising antiferromagnet records its path as a string of flipped spins, and its retraceable paths form a Bethe lattice~\cite{Bulaevskii1968,BrinkmanRice1970,Grusdt2018,Nielsen2022}, with strings and polarons observed in quantum gas microscopes~\cite{Chiu2019,Koepsell2019,Ji2021}.
Orbital order provides the Ising background for charge motion in orbitally ordered insulators~\cite{F15_2000,F02_2008}, and the layer order of a Wigner crystal provides the analogous background for the motion of a doped charge.
Neural-network variational Monte Carlo~\cite{Carleo2017,Pfau2020,Hermann2020,Cassella2023,LiSolid2022,Wilson2023,Pescia2024} now treats correlated continuum states in moiré materials, including Wigner crystals and Wigner molecules~\cite{Geier2025,GeierFu2026,LiWigner2025,KhalifaChatterjee2026}.
However, the electron-hole asymmetry of a bilayer Wigner crystal doped with a single charge remains unknown across the tunneling-driven evolution from layer polarization to layer coherence.

In this Letter, we show that a bilayer moiré Wigner crystal at total filling 2/3 also carries an electron-hole asymmetry.
More interestingly, this asymmetry differs in its mechanism between weak and strong interlayer tunneling.
Neural-network variational Monte Carlo finds a layer-polarized Wigner crystal at weak tunneling, a layer-coherent Wigner crystal at strong tunneling and a Fermi liquid at weak repulsion.
In the layer-polarized crystal, a hole trails a string of misplaced electrons on an emergent, exactly solvable Bethe lattice.
The string leaves the hole a smaller quasiparticle weight than an added electron, the reverse of a single layer, and a thicker spacer shortens the string and shrinks this asymmetry.
Stronger tunneling makes the layers coherent and restores the single-layer asymmetry, the added electron losing its quasiparticle weight and erasing charge order.
The string of a pinned hole appears in the charge and the quantum weight~\cite{Onishi2025} of the opposite layer, exposing the hidden layer order to scanning probes.

\textit{Moiré bilayer model.---}
A moiré bilayer stacks two moiré layers with aligned moiré lattices, separated by a spacer of thickness $d$ and coupled by interlayer tunneling $t$ [Fig.~\ref{fig:1}(a)].
Our model is motivated by angle-aligned WS$_2$/bilayer WSe$_2$/WS$_2$, a stack of two WSe$_2$/WS$_2$ interfaces with Coulomb-coupled triangular moiré lattices of nearly equal period that trap interlayer excitons~\cite{Zeng2023}.
Within each layer the carriers move as free particles of effective mass $m^*$ in a moiré potential $V_M$, the continuum description of transition-metal dichalcogenide moiré bands~\cite{Wu2018}.
We consider spin-polarized electrons, as realized in moiré semiconductors by spontaneous ferromagnetism~\cite{Cai2023,Park2023,Anderson2023} or by a magnetic field~\cite{Tang2020,Tang2023Wigner,Ciorciaro2023}, in two layers on one triangular moiré lattice of period $a_M$. Their Hamiltonian is
\begin{align}
H={}&\sum_i\left[\frac{\mathbf p_i^2}{2m^*}+V_M(\mathbf r_i)-t\,\tau^x_i\right]\nonumber\\
&+\sum_{i<j}\left[\frac{e^2}{\epsilon r_{ij}}-J(r_{ij})\left(1-\tau^z_i\tau^z_j\right)\right],\label{eq:1}
\end{align}
 with layer pseudospin Pauli matrices $\tau_i$ and $\tau_i^z=+1$ ($-1$) in the top (bottom) layer.
At in-plane separation $r$, the interlayer coupling $J(r)$ is half the difference between the same-layer and opposite-layer Coulomb repulsions,
\begin{equation}
J(r)=\frac{e^2}{2\epsilon}\left[\frac1r-\frac1{\sqrt{r^2+d^2}}\right].\label{eq:2}
\end{equation}
Here $\epsilon$ is the dielectric constant.
At $d=2$ nm and $\epsilon=2.5$, the nearest-neighbor coupling is $J(a_M)=1.1$ meV.
The spacer and the layer alignment together set $t$, so $t$ and $d$ vary independently, from Coulomb-coupled layers~\cite{Zeng2023} to hybridized layers~\cite{B_Lian2023,B_Ouyang2026}.

We solve Eq.~(\ref{eq:1}) by neural-network variational Monte Carlo with a self-attention neural quantum state~\cite{Geier2025} for 18 electrons in 27 moiré cells, as detailed in the Supplemental Material~\cite{SM}.
We use $a_M=8.03$ nm, $m^*=0.35m_e$ and a moiré potential of amplitude 15 meV and phase $\pi/4$, the WSe$_2$/WS$_2$ parameters of Refs.~\cite{ZhangYuanFu2020,Geier2025}, with $d=2$ nm unless stated otherwise.
At $\epsilon=2.5$, states of 17 and 19 electrons carry a hole and an added electron at a doping of 1/27.
The quasiparticle weights $Z_h$ of the hole and $Z_e$ of the added electron, the squared overlaps with the undoped crystal after the removal or addition of one electron, measure the dressing of each doped charge.
A single layer, the limit of Eq.~(\ref{eq:1}) at strong tunneling, is the reference for both weights.

\textit{Electronic phase diagram.---}
For the undoped bilayer at total filling 2/3, we find a phase diagram comprising a layer-polarized Wigner crystal, a layer-coherent Wigner crystal and a Fermi liquid as the dielectric constant $\epsilon$ and interlayer tunneling $t$ vary [Fig.~\ref{fig:1}(b)].
In the layer-polarized crystal the electrons occupy the two sublattices of a honeycomb, one sublattice in each layer, and one third of the moiré sites stays empty [Figs.~\ref{fig:1}(a) and \ref{fig:1}(c)].
By contrast, each electron in the layer-coherent crystal spreads over both layers ($\langle\tau^x\rangle=0.92$ per electron at $t=3$~meV), while the honeycomb charge pattern persists [Figs.~\ref{fig:1}(a) and \ref{fig:1}(d)].
In the Fermi liquid, the density follows the moiré potential on every site, and both orders vanish [Fig.~\ref{fig:1}(e)].

\begin{figure}[t]
\centering\includegraphics[width=\columnwidth]{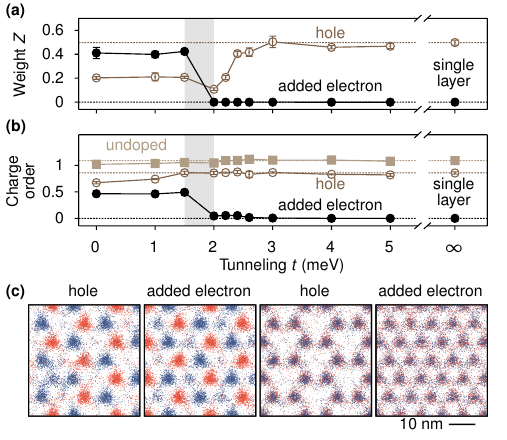}
\caption{Electron-hole asymmetry across the change in layer order, in 27 moiré cells at $d=2$ nm and $\epsilon=2.5$.
(a) Quasiparticle weights of the hole (open circles) and the added electron (filled circles).
(b) Charge order of both doped states and of the undoped crystal (squares), relative to the undoped value at $t=0$.
Dotted lines extend the single-layer values at $t=\infty$.
Shading marks the loss of layer order of the doped states.
Error bars combine one standard error and checkpoint changes in quadrature~\cite{SM}.
(c) Sampled electron positions of a hole and an added electron, calculated at $t=0$ (left) and $3$ meV (right), colors as in Fig.~\ref{fig:1}(a).}
\label{fig:2}
\end{figure}

Two competitions shape the phase diagram.
Kinetic energy opposes repulsion-driven crystallization, while tunneling weakens the layer order favored by interlayer coupling.
A larger $\epsilon$ weakens the repulsion, and the crystal becomes a Fermi liquid, as in a single layer~\cite{Geier2025}.
At fixed $t=2.5$ meV, the layer-coherent crystal melts between $\epsilon=4.5$ and $5.5$ [Fig.~\ref{fig:1}(b)].
Within the crystal, the Ising coupling $J$ favors opposite layers for neighboring electrons, while tunneling acts as a transverse field that mixes the two layer states.
At $\epsilon=2.5$ and $d=2$ nm, layer order vanishes between $t=2.3$ and $2.4$ meV, yet charge order stays within 10\% of its zero-tunneling value up to $5$ meV [Fig.~\ref{fig:1}(f)].
A thicker spacer strengthens $J$ and raises the tunneling threshold for loss of layer order from $0.9$--$1.0$ meV at $d=1$ nm to $4.0$--$4.5$ meV at $d=3$ nm [Fig.~\ref{fig:1}(g)].

\textit{Tunable electron-hole asymmetry.---}
Both Wigner crystals carry an electron-hole asymmetry, but the relative quasiparticle weight of the hole and the added electron is reversed between the two, tuned by interlayer tunneling [Fig.~\ref{fig:2}(a)].
Accordingly, the more heavily dressed charge, the one with the smaller weight, is the hole at weak tunneling and the added electron at strong tunneling.
At $t=0$ the hole keeps a quasiparticle weight of $Z_h=0.20\pm0.01$, half of the $Z_e=0.41\pm0.05$ of the added electron, so the layer-polarized crystal rearranges more around a missing electron than around an extra one.
A single layer shows the reverse order, with $Z_h=0.50\pm0.02$ and $Z_e$ below 0.001.
In a single layer the hole loses half of its weight to the relaxation of the crystal, as shown in the Supplemental Material~\cite{SM}.
At 3 meV the bilayer has taken the single-layer order, with $Z_h=0.50\pm0.05$ and no weight left for the added electron.
The reversal takes place between 1.5 and 2 meV, as the doped states lose their layer order [Fig.~\ref{fig:2}(a)].

At weak tunneling, the layer-polarized crystal owes its electron-hole asymmetry to the response of its layer order to doping.
Relative to the undoped crystal the hole adds 0.97 misplaced electrons, electrons in the layer opposite to the layer of their sublattice, whereas the added electron adds 0.27.
By contrast, the charge order survives in both doped states at weak tunneling, and the hole combines the smaller weight with the larger charge order.
The charge order at $t=0$ is $0.67\pm0.02$ with a hole and $0.47\pm0.04$ with an added electron [Fig.~\ref{fig:2}(b)], and the sampled electron positions keep the honeycomb [Fig.~\ref{fig:2}(c)].

In the layer-coherent crystal the asymmetry instead arises from the response of the charge order, as imaged in single-layer crystals~\cite{G_Berger2026}, with the added electron losing its weight and erasing this order [Figs.~\ref{fig:2}(a) and \ref{fig:2}(b)].
The weight $Z_e$ is zero within an error below 0.001 at 3, 4 and 5 meV, as in a single layer.
The charge order of the state with an added electron falls from $0.49\pm0.03$ at 1.5 meV to $0.05\pm0.01$ at 2 meV and $0.01\pm0.02$ at 3 meV and below 0.002 at 4 and 5 meV, and at 3 meV the sampled electron positions cover every moiré site [Fig.~\ref{fig:2}(c)].
The state with a hole keeps the honeycomb and a charge order of 0.82 to 0.88, compared with $0.86\pm0.02$ in a single layer.

\begin{figure}[t]
\centering\includegraphics[width=\columnwidth]{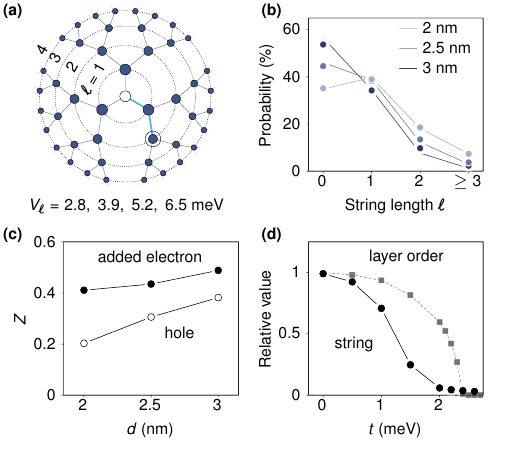}
\caption{String dressing and quasiparticle weights.
(a) Bethe lattice of hole paths.
Rings denote string lengths $\ell$ with shell energies $V_\ell$.
The open ring marks the endpoint of the highlighted two-hop path.
(b) Sampled string-length probabilities (symbols) and the closed-form solution (lines).
The solution is fitted at $d=2$ nm and predicts the distributions at 2.5 and 3 nm.
(c) Quasiparticle weights of the hole and the added electron against the spacer thickness at $t=0$.
(d) Fraction of selected hole samples with one unbroken string (circles) and the relative layer order of the undoped crystal (squares) against tunneling.}
\label{fig:3}
\end{figure}

\textit{Electron-hole asymmetry from a string.---}
At zero interlayer tunneling, the paths of a hole in the layer-polarized crystal form a Bethe lattice rooted at the site of the removed electron [Fig.~\ref{fig:3}(a)].
A hopping electron keeps its layer index, so each forward step adds one misplaced electron to the string and retracing a step removes one.
Each node represents a path, its depth gives the string length, and the electrostatic cost of the misplaced electrons sets the string tension.
At $d=2$ nm the solution with one fitted hopping amplitude reproduces the sampled string-length probabilities to within 0.8 percentage points [Fig.~\ref{fig:3}(b)].
Sections S4 and S5 of the Supplemental Material~\cite{SM} give the configuration analysis~\cite{KhalifaChatterjee2026} and the exact solution.

The Bethe-lattice solution links the heavier dressing of the hole to the probability of a zero-length string.
Removing an electron leaves the surrounding layer pattern intact, so only the wave function at the root contributes to the overlap with the bare hole.
At $d=2$ nm the model gives a quasiparticle weight of 0.35, accounting for most of the reduction from unity to $0.20\pm0.01$ in the full calculation.
An added electron occupies an empty hexagon center~\cite{Li2024}.
Each center has three neighbors in each layer, so hopping between centers preserves the layer pattern and leaves no string.

The Bethe-lattice picture suggests two ways to tune the electron-hole asymmetry.
A thicker spacer weakens the asymmetry by favoring shorter strings, while interlayer tunneling allows the string to break.
From 2 to 3 nm the string tension more than doubles, shifting the distribution toward shorter strings as predicted with the hopping held fixed [Fig.~\ref{fig:3}(b)].
The hole weight nearly doubles, and the electron-to-hole weight ratio falls from $2.0\pm0.3$ to $1.3\pm0.1$ [Fig.~\ref{fig:3}(c)].
Tunneling lets a misplaced electron return to its favored layer before the undoped crystal loses layer order.
At $t=2$ meV, only 6\% of hole samples with every electron on a honeycomb site retain an unbroken string [Fig.~\ref{fig:3}(d)].
Even then, removing one electron reduces the layer order of the 27-cell crystal from 0.58 to below 0.001.

\begin{figure}[t]
\centering\includegraphics[width=\columnwidth]{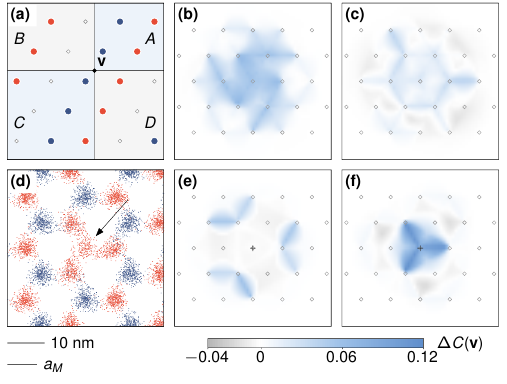}
\caption{Quantum-weight maps of doped charges at $\epsilon=2.5$, $t=0$ and $d=2$ nm.
(a) Two cuts through a vertex $\mathbf v$ define the quadrants $A$--$D$ of Eq.~(\ref{eq:4}).
(b),(c) Excess total quantum-weight maps $\Delta C(\mathbf v)$ of a hole and an added electron relative to the undoped crystal.
Both maps are centered on a fixed honeycomb site, without alignment to the doped charge.
(d) Sampled electron positions aligned to the root of the string (arrow), representing a pinned hole.
Navy and red denote the layer of the hole and the opposite layer.
(e),(f) Excess quantum-weight maps in these two layers, respectively.
The cross marks the root and open circles mark moir\'e sites.
All four maps are averaged over the orientation of the cuts and share color and spatial scales.}
\label{fig:4}
\end{figure}

\begingroup\clubpenalty=10000
\textit{Electron-hole asymmetry in charge fluctuations.---}
Electron-hole asymmetry in the layer-polarized crystal is visible in local charge fluctuations.
The quantum weight $\mathcal{K}$, measured by inelastic x-ray scattering~\cite{Balut2025}, quantifies charge fluctuations~\cite{Onishi2025}.
We express it as a spatial integral,
\begin{equation}
\mathcal{K}=\frac{\pi^2}{A}\int d^2v\,\langle C(\mathbf v)\rangle_\varphi ,\label{eq:3}
\end{equation}
\endgroup
with the crystal area $A$ and an average over the cut orientation $\varphi$ (see Supplemental Material~\cite{SM} for the derivation).
For each orientation, the local fluctuation map is
\begin{equation}
C(\mathbf v)=-\mathrm{Cov}(N_A,N_C)-\mathrm{Cov}(N_B,N_D).\label{eq:4}
\end{equation}
Here $N_A,\ldots,N_D$ count the electrons in the respective quadrants formed by two perpendicular cuts through $\mathbf v$ [Fig.~\ref{fig:4}(a)].
Relative to the undoped crystal, the maps show the excess charge fluctuations $\langle\Delta C(\mathbf v)\rangle_\varphi=\langle C_{\mathrm{doped}}(\mathbf v)-C_{\mathrm{undoped}}(\mathbf v)\rangle_\varphi$.
At zero interlayer tunneling, a hole [Fig.~\ref{fig:4}(b)] induces stronger local charge fluctuations than an added electron [Fig.~\ref{fig:4}(c)].
Within $2a_M$, the integrated excess signal $\pi\int d^2v\,\langle\Delta C(\mathbf v)\rangle_\varphi$ is $0.91\pm0.03\,a_M^2$ for the hole, exceeding that for the added electron by $0.70\pm0.05\,a_M^2$ and reversing the order of the quasiparticle weights.

Layer-resolved charge fluctuations further reveal a strong disturbance of the opposite layer by the hole.
Figure~\ref{fig:4}(d) shows opposite-layer charge at the site of the removed electron, revealing a local disruption of layer order at the string root.
In the undoped crystal this site belongs to the layer of the hole.
To represent a hole pinned by a defect, we evaluate Eq.~(\ref{eq:4}) separately in each layer.
Figures~\ref{fig:4}(e) and \ref{fig:4}(f) show the excess fluctuation maps $\langle\Delta C_\ell(\mathbf v)\rangle_\varphi$ for the layer of the hole and the opposite layer, respectively.
Integration within $2a_M$ of the string root gives $0.47\,a_M^2$ in the opposite layer and $0.24\,a_M^2$ in the hole layer.
The hole thus enhances local charge fluctuations nearly twice as much in the opposite layer.
A layer-resolved charge image could therefore identify the string through opposite-layer occupation at its root, while repeated measurements of electron positions could test the predicted contrast in fluctuations between the two layers.
Such imaging builds on scanning-probe control of individual charges in monolayer crystals~\cite{Li2024} and tunneling measurements of layer polarization in twisted MoTe$_2$ and WSe$_2$~\cite{Thompson2025,Zhang2025}.

\textit{Conclusion.---}
We have shown that the electron-hole asymmetry of a bilayer moiré Wigner crystal has two mechanisms, selected by interlayer tunneling.
In the layer-polarized crystal the layer order responds, forming a string on an emergent Bethe lattice behind a hole and none behind an added electron.
In the layer-coherent crystal the charge order responds, surviving a hole and yielding to an added electron as in a single layer.
The string is the layer counterpart of the spin string in an Ising antiferromagnet~\cite{Bulaevskii1968,BrinkmanRice1970,ShraimanSiggia1988}, but electrostatics sets its tension in place of exchange, so a thicker spacer raises this tension and weakens the asymmetry.
Layer-resolved scanning probes detect the string of a pinned hole as charge of the opposite layer on the site of the removed electron, and the quantum weight resolves the fluctuations of this string by layer.
The same probes test the layer-polarized crystal itself, our prediction for the layer arrangement of the incompressible state detected optically at total filling 2/3~\cite{Zeng2023}.
The layer arrangements at the other fractional total fillings of Coulomb-coupled moiré lattices~\cite{Zeng2023}, equally hidden from optics, await the same test.
More broadly, the dressing of a single doped charge records orders invisible in the total charge.

\begin{acknowledgments}
\textit{Acknowledgments.---}
H.S. and I.L. developed and performed the neural-quantum-state calculations.
H.S. and Y.K. wrote the manuscript.
Y.K. formulated the research ideas, coordinated the project, and supervised the research.
This work was supported by the National Research Foundation of Korea (NRF) grant funded by the Korea government (MSIT) (No.
RS-2026-25486466).
This research was supported by Basic Science Research Program through the National Research Foundation of Korea (NRF) funded by the Ministry of Education (No.
RS-2019-NR040081).
The authors declare no competing interests.
\end{acknowledgments}

\textit{AI Use Disclosure.---}
The authors acknowledge substantive use of AI tools to assist with research and development of results presented here.

\textit{Data availability.---}
The data and code supporting this study are available from the corresponding author upon reasonable request.

\nocite{C_Gaggioli2026,C_Graham2026,Bohrdt2020,MaYu2025,Barborini2018,vonGlehn2023,MartensGrosse2015,LiForward2024,FermiNetCode2020,JAX2018,KFACJAX2022,folx2023,StarykhReiter1996,ChernyshevLeung1999}
\bibliographystyle{apsrev4-2}
\bibliography{references}

\end{document}